\documentclass[aps,pra,reprint,superscriptaddress,amsmath,amssymb]{revtex4-2}
\usepackage{amsthm}
\usepackage[hidelinks]{hyperref}
\hypersetup{pdftitle={Every two-ququart PPT state has Schmidt number at most three},
 pdfauthor={Soojoon Lee},
 pdfsubject={A Schmidt number bound for PPT states and decomposability of three-positive maps}}
\newtheorem{theorem}{Theorem}
\newtheorem{lemma}[theorem]{Lemma}
\newtheorem{corollary}[theorem]{Corollary}
\newcommand{\C}{\mathbb C}
\newcommand{\id}{\mathrm{id}}
\newcommand{\SN}{\operatorname{SN}}
\newcommand{\Tr}{\operatorname{Tr}}

\newcommand{\ket}[1]{\lvert #1\rangle}
\newcommand{\bra}[1]{\langle #1\rvert}
\newcommand{\proj}[1]{\ket{#1}\!\bra{#1}}
\newcommand{\ip}[2]{\langle #1,#2\rangle}
\begin{document}
\title{Every two-ququart PPT state has Schmidt number at most three}
\author{Soojoon Lee}
\email[]{level@khu.ac.kr}
\affiliation{Department of Mathematics and Research Institute for Basic Sciences,
Kyung Hee University, Seoul 02447, Korea}
\affiliation{School of Computational Sciences, Korea Institute for Advanced Study,
Seoul 02455, Korea}
\date{December 7, 2026}
\begin{abstract}
Bipartite states with positive partial transpose (PPT) can have large
Schmidt number as the local dimensions increase. We ask whether a PPT
state can have maximal Schmidt number when both local systems have
dimension four. We prove that every two-ququart PPT state has Schmidt
number at most three. More precisely, we show that on either subsystem
one can choose a rank-two projection for which the outcome has nonzero
probability and the conditional state is separable. To find such a
projection, we first choose two local vectors for which the
off-diagonal blocks of the corresponding local filter output have a
common kernel vector. This allows us to apply the $2\otimes3$ PPT
criterion and then recover a separable orthogonal compression. By duality, we also show that every
three-positive linear map from $M_4(\C)$ to $M_4(\C)$ is decomposable.
\end{abstract}
\maketitle
\raggedbottom

\section{Introduction}
For a bipartite pure state, the Schmidt rank counts the number of
nonzero terms in its Schmidt decomposition. For a mixed state $\rho$, its Schmidt
number $\SN(\rho)$ is the least $k$ for which $\rho$ admits a
decomposition into pure states of Schmidt rank at most $k$
\cite{Terhal}. Thus, if a two-ququart state has Schmidt number four,
every pure-state decomposition of it must contain a vector with four
nonzero Schmidt coefficients.

Positivity under partial transposition places restrictions on the
Schmidt number that depend on the local dimensions. For qubit--qutrit
states, the positive-partial-transpose (PPT) criterion characterizes
separability \cite{Peres,HHH}. For two qutrits, Sanpera, Bru\ss, and
Lewenstein conjectured that all PPT states have Schmidt number at most
two \cite{Sanpera}. This bound follows from the result of Yang, Leung,
and Tang that every $2$-positive map from $M_3(\C)$ to $M_3(\C)$ is
decomposable \cite{Yang}. In higher dimensions, Huber \emph{et al.}\
constructed PPT states whose Schmidt number grows linearly with the
local dimension \cite{Huber}. Johnston and Lovitz subsequently showed
that, for equal local dimensions $d$, the ratio of the largest PPT
Schmidt number to $d$ tends to one \cite{JL}. Whether a PPT state
can attain the maximal value $d$ also arises in the study of spectral
conditions for maximal Schmidt number \cite{AnLee}.

Christandl, M\"uller-Hermes, and Wolf state the general conjecture in
terms of Choi matrices \cite{CMW}. In the language of states, it says
that every PPT state on $\C^d\otimes\C^d$ has Schmidt number at most
$d-1$ for $d\geq2$. They show that if the conjecture holds in all
dimensions, then every PPT channel on $M_d(\C)$ becomes entanglement
breaking after $2^{d-1}-1$ successive uses \cite{CMW}. Here a PPT
channel is a quantum channel whose Choi matrix is PPT.

In this paper, we prove the $d=4$ case of this conjecture.
Our approach is to project one subsystem onto a
two-dimensional subspace. By the local-projection bound
\cite{Chen,Krebs}, a single nonzero separable output suffices to
exclude Schmidt number four for the input. The difficulty is that the
output acts on $\C^2\otimes\C^4$, where PPT entangled states already
exist \cite{Horodecki97}. Aguilera Ayuso studied this reduction for
examples supported on the symmetric subspace \cite{Aguilera}. We
show that for every two-ququart PPT state one can choose the
projecting subspace so that its compression is separable. We formulate
the result as follows.
\begin{theorem}\label{thm:main}
Let $\rho$ be a PPT state on $\C^4\otimes\C^4$. There exists a
rank-two orthogonal projection $P$ on the first subsystem for which
\begin{equation}
 \rho_P=(P\otimes I)\rho(P\otimes I)
 \label{eq:compression}
\end{equation}
is a nonzero separable operator. In particular, $\SN(\rho)\leq 3$.
\end{theorem}
By exchanging the two subsystems, we can choose which party performs
the projection. The theorem then gives a measurement outcome of
probability $\Tr\rho_P>0$ whose conditional state
$\rho_P/\Tr\rho_P$ is separable.

Throughout, we write $A=B=\C^4$ and fix orthonormal bases. We take the
partial transpose $\Gamma=T\otimes\id$ on $A$. We call a positive
operator separable if it is a finite sum of projectors onto
unnormalized product vectors. For $H\geq0$ with $\Tr H>0$, we set
$\SN(H)=\SN(H/\Tr H)$.

The remainder of this paper is organized as follows. In
Sec.~\ref{sec:choose}, we choose local vectors for which the two
off-diagonal blocks have a common kernel vector. In
Sec.~\ref{sec:separate}, we use this condition to reduce the
separability problem from $2\otimes4$ to $2\otimes3$. In
Sec.~\ref{sec:proof}, we construct a separable compression and apply
the local-projection bound to prove Theorem~\ref{thm:main}. We give
an explicit two-ququart PPT state of Schmidt number two in
Sec.~\ref{sec:example} and derive the decomposability of three-positive
maps on $M_4(\C)$ in Sec.~\ref{sec:maps}. Finally, in
Sec.~\ref{sec:conclusion}, we discuss consequences for compositions
of PPT channels and ask whether a two-ququart PPT state can attain
Schmidt number three.

\section{Choosing the local subspace}
\label{sec:choose}
We first consider the case in which $\ker\rho$ contains no nonzero
product vector. To describe how a choice of two local directions
affects the compression, we write
$\rho=\sum_{i,j=1}^4\ket i\!\bra j\otimes R_{ij}$. For $u,v\in A$,
we define
\begin{equation}
 R_{uv}=(\bra u\otimes I)\rho(\ket v\otimes I)
       =\sum_{i,j}\overline{u_i}v_j R_{ij}.
 \label{eq:block}
\end{equation}
Since $R_{vu}=R_{uv}^\dagger$, it suffices for our
construction to find independent $u,v$ such that $R_{uv}$ and its
adjoint annihilate the same nonzero vector. We obtain these vectors
by applying a theorem on partially conjugated product vectors.

\begin{lemma}\label{lem:kernel}
Let $\rho\geq0$ on $A\otimes B$. If $\ker\rho$ contains no nonzero
product vector, there exist linearly independent $u,v\in A$ and a unit
vector $w\in B$ such that
\begin{equation}
 R_{uv}w=R_{vu}w=0 .
 \label{eq:kernel}
\end{equation}
\end{lemma}

\begin{proof}
We express the two equations as conditions on a product vector in
$A\otimes A\otimes B$. Define two complex-linear maps from this space
to $B$ by their action on basis tensors,
\begin{align}
 L_1(\ket i\otimes\ket j\otimes w)&=R_{ij}w,\nonumber\\
 L_2(\ket i\otimes\ket j\otimes w)&=R_{ji}w .
 \label{eq:maps}
\end{align}
Put $D_s=\ker L_s$ for $s=1,2$. By Eq.~\eqref{eq:block}, the
conditions in Eq.~\eqref{eq:kernel} are precisely
\begin{equation}
 \bar u\otimes v\otimes w\in D_1,\qquad
 u\otimes\bar v\otimes w\in D_2 ,
 \label{eq:conjugates}
\end{equation}
where the bar denotes entrywise conjugation. Indeed, the second map
gives $\sum_{ij}u_i\overline{v_j}R_{ji}w=R_{vu}w$.

We now apply Theorem~1.1(iii) of Kiem, Kye, and Na \cite{Kiem}.
Their theorem guarantees that
Eq.~\eqref{eq:conjugates} has a nonzero product solution if the sum of
the two codimensions is less than the sum of the projective dimensions
and the sign matrix has full row rank. The codimensions sum to at
most $4+4=8$, since both maps take values in $B$. The projective
dimensions sum to $3+3+3=9$. Marking the conjugated factors with a
minus sign gives the sign matrix
\begin{equation}
 \begin{pmatrix}
 -1& 1&1\\
  1&-1&1
 \end{pmatrix}.
 \label{eq:sign}
\end{equation}
The minor in columns one and three is $-2$, so a solution with
$u,v,w\ne0$ exists.

If $v=\lambda u$, then $R_{uv}=\lambda R_{uu}$ with $\lambda\ne0$.
Equation~\eqref{eq:kernel} would then give
$\ip{w}{R_{uu}w}=\|\rho^{1/2}(u\otimes w)\|^2=0$.
This would put the nonzero product vector $u\otimes w$ in $\ker\rho$.
Thus $u,v$ are independent, and we may normalize $w$.
\end{proof}

\section{Separability of the compression}
\label{sec:separate}
To use the common kernel vector $w$, we must also account for the
diagonal blocks. Although both off-diagonal blocks annihilate $w$, a
diagonal block can still couple $w$ to $w^\perp$. We show how to
subtract a product term for each such block while preserving positivity
of both the operator and its partial transpose.
\begin{lemma}\label{lem:subtract}
Let $H$ be a positive semidefinite PPT operator on $\C^2\otimes\C^4$
with block form
\begin{equation}
 H=\begin{pmatrix}D_0&F\\ F^\dagger&D_1\end{pmatrix}.
\end{equation}
If $Fw=F^\dagger w=0$ for some unit vector $w$, then $H$ is separable.
\end{lemma}

\begin{proof}
Set $e_j=\ket j\otimes w$, $h_j=\ket j\otimes D_jw$, and
$a_j=\ip{w}{D_jw}\geq0$ for $j=0,1$. Partial transposition interchanges
the off-diagonal blocks. Thus for either $M=H$ or $M=H^\Gamma$,
\begin{equation}
 Me_j=h_j,\qquad \ip{e_i}{h_j}=\delta_{ij}a_j .
 \label{eq:columns}
\end{equation}
For any $M\geq0$ and $e$ with $\ip{e}{Me}>0$, Cauchy--Schwarz for
the form $\ip{x}{My}$ gives
\begin{equation}
 M-\frac{\ket{Me}\!\bra{Me}}{\ip{e}{Me}}\geq0 .
 \label{eq:cs}
\end{equation}
If $a_j=0$, then $\|M^{1/2}e_j\|^2=0$ and hence $h_j=Me_j=0$.
For the indices with $a_j>0$, we apply Eq.~\eqref{eq:cs} successively. Since
$\ip{e_i}{h_j}=0$ for $i\ne j$, subtracting the term for one index
leaves the column for the other unchanged. Thus both choices of $M$
remain positive after subtracting
\begin{equation}
 D=\sum_{j:\,a_j>0}\frac{\proj{h_j}}{a_j}.
\end{equation}

Each term is a product operator fixed by partial transposition on the
first subsystem. Hence $K=H-D$ and $K^\Gamma=H^\Gamma-D$ are positive.
Equation~\eqref{eq:columns} gives $Ke_0=Ke_1=0$, so $K$ is supported
on $\C^2\otimes w^\perp$. We can now apply the $2\otimes3$ PPT criterion
\cite{Peres,HHH} on this subspace to conclude that $K$ is separable.
Adding back the product terms in $D$ proves the lemma.
\end{proof}

\section{Proof of Theorem~\ref{thm:main}}\label{sec:proof}
We now construct the projection in Theorem~\ref{thm:main}. We first
pass from a pair of linearly independent local vectors $u,v$ satisfying
Eq.~\eqref{eq:kernel} for some unit $w$ to an orthogonal projection
onto $S=\operatorname{span}\{u,v\}$.
Let $L:\C^2\to A$ have columns $u,v$. The operator
$H=(L^\dagger\otimes I)\rho(L\otimes I)$ is positive semidefinite, and
$H^\Gamma=(L^{\mathsf T}\otimes I)\rho^\Gamma(\bar L\otimes I)\geq0$.
The upper-right block of $H$ is $R_{uv}$, so Lemma~\ref{lem:subtract}
implies that $H$ is separable. To recover the orthogonal compression
even when $u,v$ are not orthogonal, set
\begin{equation}
 G=L^\dagger L,\qquad W=LG^{-1},\qquad P=WL^\dagger .
 \label{eq:proj}
\end{equation}
Since the columns of $L$ are independent, $G$ is invertible and
$P=L(L^\dagger L)^{-1}L^\dagger$ is the orthogonal projection onto $S$.
The identity $\rho_P=(W\otimes I)H(W^\dagger\otimes I)$ shows that
each product term of $H$ gives a product term of $\rho_P$.
It remains to choose $u,v,w$ so that the output has positive trace.

\emph{Case 1. The kernel contains no nonzero product vector.}
Take $u,v,w$ from Lemma~\ref{lem:kernel} and normalize $u$.
Since $u\otimes w\in S\otimes B$ and $u\otimes w\notin\ker\rho$,
we have $\Tr\rho_P\geq\ip{u\otimes w}{\rho(u\otimes w)}>0$.

\emph{Case 2. The kernel contains a nonzero product vector.}
Choose unit vectors $u,w$ with $\rho(u\otimes w)=0$. The identity
\begin{equation}
 \ip{\bar u\otimes w}{\rho^\Gamma(\bar u\otimes w)}
 =\ip{u\otimes w}{\rho(u\otimes w)}=0
\end{equation}
and $\rho^\Gamma\geq0$ give $\rho^\Gamma(\bar u\otimes w)=0$
(cf.~Ref.~\cite{Kraus}). For every unit $v\perp u$ we therefore have
\begin{align}
 R_{vu}w&=(\bra v\otimes I)\rho(u\otimes w)=0,\nonumber\\
 R_{uv}w&=(\bra{\bar v}\otimes I)
               \rho^\Gamma(\bar u\otimes w)=0 .
\end{align}
Thus every plane $\operatorname{span}\{u,v\}$ of this form gives a
separable compression. To choose one with nonzero trace, let
$v_1,v_2,v_3$ be an orthonormal basis of $u^\perp$ and put
$P_j=\proj u+\proj{v_j}$. Since $\sum_j P_j=I+2\proj u$,
\begin{equation}
 \sum_{j=1}^3 \Tr\rho_{P_j}
 =1+2\ip{u}{\rho_Au}\geq1,\qquad \rho_A=\Tr_B\rho .
 \label{eq:success}
\end{equation}
In this case we can therefore choose a projection with success
probability at least $1/3$.

To pass from the conditional state to the input, we use the bound of
Chen, Yang, and Tang for a rank-$r$ local projection with nonzero output
on a $d$-dimensional subsystem \cite[Lemma~15(i)]{Chen} (see also
Ref.~\cite{Krebs}). It states that
\begin{equation}
 \SN(\rho)\leq\SN(\rho_P)+d-r.
 \label{eq:lift}
\end{equation}
To see why this bound holds for mixed states, write $\rho=XX^\dagger$
and choose a decomposition
$\rho_P=CC^\dagger$ whose columns have Schmidt rank at most
$\SN(\rho_P)$. Pad $X$ and $C$ with zero columns to a common width
and set $Y=(P\otimes I)X$. Since $YY^\dagger=CC^\dagger$, there is a unitary
$U$ with $YU=C$. Indeed, the rows of $Y$ and $C$ have identical Gram
matrices, so the isometry between their spans extends to a unitary.
The columns of $XU$ decompose $\rho$. Each is the sum of its projected
column in $C$ and a vector supported on $\ker P\otimes B$.
The latter has Schmidt rank at most $d-r$, which proves
Eq.~\eqref{eq:lift} by subadditivity of Schmidt rank.

In either case we have obtained $\SN(\rho_P)=1$ with $d=4$ and $r=2$.
Equation~\eqref{eq:lift} now gives $\SN(\rho)\leq 1+(4-2)=3$,
as claimed.

\section{A PPT state of Schmidt number two}\label{sec:example}

Let $P_\pm=(I\pm F)/2$, where $F\ket{ij}=\ket{ji}$ is the swap.
In the basis indexed by $0,1,2,3$, consider the state
\begin{equation}
 \ket{v}=\frac{\ket{01}+\ket{23}}{\sqrt 2},\qquad
 \rho_2=\frac{P_++\proj{v}}{11}.
 \label{eq:sn-two-example}
\end{equation}
Here $\Tr P_+=10$ and $P_+/10$ is the uniform average of the product
projectors $\proj{x}^{\otimes2}$ over unit vectors $x\in\C^4$
\cite[Prop.~6]{HarrowSym}. Thus $\SN(\rho_2)\leq2$.

For PPT, observe that $P_+^\Gamma=(I+\proj{\Omega})/2\geq I/2$,
where $\ket{\Omega}=\sum_i\ket{ii}$. The only off-diagonal entries
of $(\proj{v})^\Gamma$ couple $\ket{03}$ and $\ket{21}$ with
amplitude $1/2$, giving minimum eigenvalue $-1/2$. Hence
$\rho_2^\Gamma\geq0$.

For entanglement, consider the antisymmetric projection
\cite{SindiciPiani,PalVertesi}. For any product vector,
$P_-\ket{xy}=(\ket{xy}-\ket{yx})/2$ has Schmidt rank at most two.
Yet $P_-\rho_2P_-$ has one-dimensional range spanned by
$\ket{01}-\ket{10}+\ket{23}-\ket{32}$, of Schmidt rank four.
Projecting a product decomposition would give a nonzero vector of
Schmidt rank at most two in this range, a contradiction.
Thus $\SN(\rho_2)=2$.

For the projection in Theorem~\ref{thm:main}, take
$P=\proj{1}+\proj{3}$ on the first subsystem. It removes $v$,
leaving a separable output with probability $5/11$ since
$\Tr_B P_+=5I/2$.

\section{Decomposability of three-positive maps}
\label{sec:maps}
We now derive a consequence for positive maps. Recall that a linear map
$\Phi$ is $k$-positive if $\id_k\otimes\Phi$ is positive. We use the
duality between $k$-positive maps and states of Schmidt number at most
$k$ to obtain the following counterpart of the two-qutrit
decomposability theorem \cite{Yang}.
\begin{corollary}\label{cor:maps}
Every $3$-positive linear map $\Phi:M_4(\C)\to M_4(\C)$ is
decomposable. There exist completely positive maps
$\Phi_1,\Phi_2$ such that $\Phi=\Phi_1+\Phi_2\circ T$.
\end{corollary}

\begin{proof}
Let $\mathcal P$ denote the positive semidefinite cone on $A\otimes B$,
and $\mathcal S_3$ the cone generated by pure states of Schmidt rank at
most three. Theorem~\ref{thm:main} gives
$\mathcal P\cap\mathcal P^\Gamma\subseteq\mathcal S_3$. Dualizing
under the trace pairing gives
\begin{equation}
 \mathcal S_3^*\subseteq
 (\mathcal P\cap\mathcal P^\Gamma)^*
 =\mathcal P+\mathcal P^\Gamma .
 \label{eq:dual}
\end{equation}
The equality uses self-duality and closedness of the sum. Indeed,
if $P_n+Q_n^\Gamma$ converges with $P_n,Q_n\geq0$, the sum of the
two nonnegative traces stays bounded. Both sequences are then bounded
and have a jointly convergent subsequence.

In the Choi convention
$C_\Phi=\sum_{ij}\ket i\!\bra j\otimes\Phi(\ket i\!\bra j)$,
$3$-positivity is equivalent to $C_\Phi\in\mathcal S_3^*$
\cite{Terhal,Yang}. Write $C_\Phi=P+Q^\Gamma$ using Eq.~\eqref{eq:dual}.
The positive matrices $P,Q$ are Choi matrices of completely positive maps
$\Phi_1,\Phi_2$, and $Q^\Gamma$ is the Choi matrix of $\Phi_2\circ T$.
\end{proof}

\section{Conclusion}\label{sec:conclusion}
We have shown that every two-ququart PPT state admits a decomposition
into pure states of Schmidt rank at most three. The proof also gives a local
measurement with a separable outcome of nonzero probability, and we
can choose which party performs it. The dimension-dependent step is
the removal of one direction on the unmeasured side. It leaves a
$2\otimes3$ PPT operator, to which the separability criterion applies.

Theorem~\ref{thm:main} supplies the hypothesis that Christandl,
M\"uller-Hermes, and Wolf identified for a pair of PPT channels on
$M_4(\C)$ \cite{CMW}. To see its role, take a qubit reference.
The first channel produces a PPT state, and the second admits a Kraus
representation in which every operator has rank at most three.
Each Kraus term is thus supported on a $2\otimes3$ subspace and is
PPT. By the separability criterion \cite{HHH}, each term is separable,
and so is their sum.
This qubit-reference property has also been obtained for arbitrary
system dimension \cite{LiuQiao,TurtureanBao}.

We can now apply the Schmidt-number iteration of Ref.~\cite{CMW} to
a sequence of ququart PPT channels. The Choi matrix of the first channel
has Schmidt number at most three, and each subsequent pair lowers its
Schmidt number by at least one until it reaches one. Hence the Choi
matrix has Schmidt number at most two after three channels, and the
composition of any five is entanglement breaking. The five-channel
bound also follows from Park's composition theorem
\cite[Theorem~5.5]{ParkIndex}, since every ququart PPT channel admits
Kraus operators of rank at most three.

It remains to determine whether our upper bound is sharp. The state
in Eq.~\eqref{eq:sn-two-example} attains Schmidt number two. Thus, if
$M_{\rm PPT}(4,4)$ denotes the largest Schmidt number of a two-ququart
PPT state, we obtain
\begin{equation}
 2\leq M_{\rm PPT}(4,4)\leq3 .
 \label{eq:interval}
\end{equation}
Krebs and Gachechiladze constructed a PPT state of Schmidt number three
on $\C^4\otimes\C^5$ \cite{Krebs}. Whether the same Schmidt number
can be attained on $\C^4\otimes\C^4$ remains open.

Our argument gives a necessary condition for any proposed example.
If a rank-three projection on either side has a nonzero separable
output, Eq.~\eqref{eq:lift} already gives $\SN(\rho)\leq2$.
A PPT state attaining three must therefore remain entangled after
every rank-three local projection with nonzero output.

One can also approach the sharpness question through positive maps.
Dinh, Ho, Le, and Vuong ask whether every $2$-positive map on
$M_4(\C)$ is decomposable \cite[Sec.~4]{DinhHoLeVuong}. By the
duality used in Sec.~\ref{sec:maps}, an indecomposable $2$-positive
map would detect a PPT state of Schmidt number at least three, which
our theorem bounds above by three. Conversely, a PPT state attaining
three could be separated from the cone of states of Schmidt number
at most two, yielding such a map. Constructing either the state or
the map would therefore settle both questions.

\section*{Data availability}
All results are analytical. No research data were generated or analyzed.

\section*{AI statement}
The author used ChatGPT (OpenAI), including \mbox{GPT-6}, to help develop the proof of Theorem~\ref{thm:main}, particularly the choice of local projection and the block-matrix calculations, as well as to assist with drafting and editing the manuscript in \LaTeX{} and formalizing parts of the proof in Lean. All mathematical steps, Lean formalizations, and calculations were independently verified by the author, who takes full responsibility for the mathematical arguments and the final manuscript.

\begin{acknowledgments}
This research was supported by the Institute of Information \&
Communications Technology Planning \& Evaluation (IITP) through a grant
funded by the Ministry of Science and ICT (MSIT)
(No.~RS-2025-02304540). The author also acknowledges support from
the National Research Foundation of Korea (NRF) through MSIT-funded grants
(Nos.~RS-2024-00432214 and RS-2022-NR068791) and from the Creation of
the Quantum Information Science R\&D Ecosystem program
(No.~RS-2023-NR068116), funded by MSIT through the NRF.
\end{acknowledgments}

\bibliography{Two_Ququart_PPT_Schmidt_Number}
\end{document}